\documentclass[11pt]{article}
\usepackage[T1]{fontenc}
\usepackage{lmodern,microtype,amsmath,amssymb,amsthm,booktabs}
\usepackage[margin=1.04in]{geometry}
\usepackage[hidelinks]{hyperref}
\hypersetup{pdftitle={Half-compressions of periodic Golay pairs and joint realization at two frequencies},
  pdfauthor={Peiwei Wu and Qian Peng}}
\newtheorem{theorem}{Theorem}[section]
\newtheorem{lemma}[theorem]{Lemma}
\newcommand{\Z}{\mathbb Z}
\newcommand{\ii}{\mathrm i}
\newcommand{\HH}{\mathcal H}
\newcommand{\RR}{\mathcal R}
\newcommand{\doi}[1]{\href{https://doi.org/#1}{doi:\,\detokenize{#1}}}

\title{Half-compressions of periodic Golay pairs and joint realization at two frequencies}

\author{Peiwei Wu \and Qian Peng\thanks{Corresponding author.}}
\date{30 November 2026}
\begin{document}
\maketitle

\begin{abstract}
We show that $50$ is the smallest length at which the half-compression conjecture of Lumsden, Kotsireas, and Bright fails. The counterexample comes from a supplementary difference family published by \DJ okovi\'c and Kotsireas. At each classical length $n=2^a10^b26^c>1$, any two representations of $2n$ as a sum of two squares can be realized simultaneously as the ordinary and alternating row sums of the same binary aperiodic Golay pair, up to signs and interchange at each frequency. The conjectured forms hold for every periodic pair at these lengths exactly when $b+c\leq1$. Using two new periodic pairs of length $130$, we extend joint realization to every length $n=50\cdot2^a10^b26^c$.
\end{abstract}

\begingroup\small
\noindent\textit{2020 Mathematics Subject Classification.} 05B20, 94A55.\par
\noindent\textit{Keywords.} Periodic Golay pairs, half-compression, complementary sequences, row sums.\par
\endgroup

\section{Introduction}

In their study of periodic Golay pairs, Lumsden, Kotsireas, and Bright \cite[\S7]{lkb} proposed two forms for the compression obtained by summing the even and odd entries of each row. At length $50$ they pointed out a possible exception, $((3,3),(9,-1))$, and reported that it did not occur in their enumeration. A pair with this compression can be obtained by shifting the second row of a pair already given by \DJ okovi\'c and Kotsireas \cite[\S6.2, case~14]{dk13}. Its ordinary row sums are $(6,8)$ and its alternating row sums are $(0,10)$. This difference between the two frequencies is what rules out the conjectured forms.

Let $A(z)=\sum_{j=0}^{n-1}A_jz^j$ for a binary row $A\in\{\pm1\}^n$. A pair $(A,B)$ is periodic Golay if
\[
  \sum_{j=0}^{n-1}(A_jA_{j+s}+B_jB_{j+s})=0
  \qquad(1\leq s<n),
\]
where indices are read modulo $n$. In the aperiodic condition the sum runs from $0$ to $n-1-s$. The periodic sum is the sum of the aperiodic correlations at $s$ and $n-s$, so an aperiodic Golay pair is also periodic.

For $t=1,-1$ write $Z_t=A(t)+\ii B(t)$. At even length $n$, both values satisfy
\begin{equation}\label{eq:circle}
                       |Z_t|^2=2n.
\end{equation}
Indeed, the two autocorrelation sums give the coefficients of
$A(z)A(z^{-1})+B(z)B(z^{-1})$ modulo $z^n-1$. Only the constant term $2n$ remains, and both $1$ and $-1$ are roots of $z^n-1$.

Write $[z]$ for the class of a Gaussian integer $z$ under multiplication by the four units and complex conjugation. For $z=x+\ii y$ this means that we remember $|x|$ and $|y|$ up to order, with multiplicity. Let
\[
                     \RR(n)=\{[x+\ii y]:x^2+y^2=2n\}.
\]
A pair has one of the conjectured half-compressions up to equivalence exactly when $[Z_1]=[Z_{-1}]$ (Lemma~\ref{lem:comp}). In particular, the two classes at length $50$ are $[10\ii]$ and $[6+8\ii]$, and the pair above realizes them together. Section~\ref{sec:fifty} proves that $50$ is the least failing positive even length.

Turyn's product \cite{turyn} constructs aperiodic pairs at the classical Golay lengths from seeds of lengths $2$, $10$, and $26$. Jenkins et al.\ \cite[Lemma~7]{jenkins} give constructions for prescribed ordinary row sums, including both classes $(2,14)$ and $(10,10)$ at length $100$. We ask for both frequencies on the same pair. At the classical lengths the two norm equations suffice.

\begin{theorem}\label{thm:main}
Let $n=2^a10^b26^c>1$, where $a,b,c$ are nonnegative integers. For every $(U,V)\in\RR(n)^2$ there is a binary aperiodic Golay pair of length $n$ with $[Z_1]=U$ and $[Z_{-1}]=V$.
\end{theorem}

\begin{theorem}\label{thm:classification}
At a classical length $n=2^a10^b26^c>1$, every binary periodic Golay pair has half-compression equivalent to one of the two forms of \cite{lkb} if and only if $b+c\leq1$.
\end{theorem}

The sufficient direction also follows from \cite[Theorem~5]{lkb}; Theorem~\ref{thm:main} yields the converse. A periodic construction extends independent prescription beyond the classical lengths.

\begin{theorem}\label{t:all}
Let $n=50\cdot2^a10^b26^c$, where $a,b,c$ are nonnegative integers. Every $(U,V)\in\RR(n)^2$ is realized by a binary periodic Golay pair of length $n$.
\end{theorem}

Section~\ref{sec:periodic} begins with a pair of targets at length $1300$ that the product of lengths $26$ and $50$ cannot realize together. It leads to two constructions at length $130$, a length listed as unsettled by \DJ okovi\'c and Kotsireas \cite[\S5]{dk15}.

\section{The least failing length}\label{sec:fifty}

Put \(a=A(1), b=B(1), c=A(-1), d=B(-1)\) for this paragraph. The half-compression of the pair is
\[
 \left(\left(\frac{a+c}{2},\frac{a-c}{2}\right),
       \left(\frac{b+d}{2},\frac{b-d}{2}\right)\right).
\]
The two forms proposed in \cite{lkb} are
\begin{equation}\label{eq:normal}
     ((0,a),(0,b)),\qquad
     \left(\left(\frac{a+b}{2},\frac{a-b}{2}\right),
           \left(\frac{a+b}{2},\frac{b-a}{2}\right)\right).
\end{equation}

\begin{lemma}\label{lem:comp}
A half-compression is equivalent to one of \eqref{eq:normal} if and only if \([Z_1]=[Z_{-1}]\).
\end{lemma}
\begin{proof}
Exchanging the two rows swaps coordinates at both frequencies. Negating one row changes both evaluations of that row by a sign. Shifts and reversals preserve the ordinary sum and the absolute alternating sum. In particular, a shift by one negates the alternating sum. A decimation by a unit modulo \(n\) preserves both sums since the unit is odd. Alternating negation of both rows interchanges the two frequencies. Thus equality of the two orbits is invariant under every generating operation of \cite{lkb}. Both forms in \eqref{eq:normal} have equal endpoint orbits.

Conversely, take \([a+\ii b]=[c+\ii d]\). If \((|c|,|d|)=(|a|,|b|)\), shift the two rows independently, where necessary, to obtain \((c,d)=(-a,-b)\). The first form follows. In the swapped case choose the shifts so that \((c,d)=(b,a)\) and obtain the second form. In either case the two ordinary row sums are preserved.
\end{proof}

\begin{theorem}\label{thm:first}
The smallest positive even length admitting a counterexample to Conjecture~1 of \cite{lkb} is $50$. At this length every ordered pair in $\RR(50)^2$ occurs.
\end{theorem}
\begin{proof}
Write $n=2m$. In any representation $x^2+y^2=4m$, both coordinates are even. For $m<25$, listing $u^2+v^2=m$ with $0\le u\le v\le4$ gives
\[
1,2,4,5,8,9,10,13,16,17,18,20
\]
as the positive represented integers less than $25$, each exactly once. Lemma~\ref{lem:comp} proves the lower bound.

At $n=50$, the two classes of norm $100$ are $U=[10\ii]$ and $V=[6+8\ii]$. The published rows give the following possibilities.
\begin{center}
\begin{tabular}{lccc}
\toprule
Source & Ordinary sums & Alternating sums & Classes \\
\midrule
\DJ okovi\'c \cite[Table~6]{dj07} & $(0,10)$ & $(10,0)$ & $(U,U)$ \\
\DJ okovi\'c--Kotsireas \cite[\S6.2, case~14, pair~2]{dk13} & $(6,8)$ & $(-8,-6)$ & $(V,V)$ \\
\DJ okovi\'c--Kotsireas \cite[\S6.2, case~14, pair~1]{dk13} & $(6,8)$ & $(0,-10)$ & $(V,U)$ \\
\bottomrule
\end{tabular}
\end{center}
For the last pair the half-compression is $((3,3),(-1,9))$. Shifting its second row by one position gives $((3,3),(9,-1))$. Since $U\ne V$, Lemma~\ref{lem:comp} excludes both proposed forms. Multiplying both rows by $(-1)^j$ at index $j$ preserves periodic complementarity and interchanges the two frequencies, giving $(U,V)$.
\end{proof}

\section{The product at the two real frequencies}

\begin{lemma}\label{lem:conj}
For an even-length aperiodic Golay pair, one can conjugate either of \(Z_1,Z_{-1}\) independently while preserving aperiodic complementarity.
\end{lemma}
\begin{proof}
Reversing a row preserves its aperiodic autocorrelation because it reverses the order of the products at each shift. For a row $B$ of even length $n$, reversal replaces $B(t)$ by $t^{n-1}B(t)$ at $t=\pm1$. It therefore conjugates $Z_{-1}$ alone. Reversing and negating $B$ conjugates $Z_1$ alone. Doing neither or both gives the remaining choices.
\end{proof}

For a row \(A\) of length \(g\), put
\[
 \HH_A(X,Y)=\sum_{j=0}^{g-1} A_j X^jY^{g-1-j},
 \qquad T^*(X,Y)=T(Y,X).
\]
Reversal interchanges \(X\) and \(Y\). The aperiodic Golay condition is the polynomial identity
\begin{equation}\label{eq:hom}
 \HH_A\HH_A^*+\HH_B\HH_B^*=2g(XY)^{g-1}.
\end{equation}
Indeed, upon setting \(Y=1\), coefficients at distance \(s\) from the middle exponent give the aperiodic correlations at \(s\), and homogeneity recovers the two-variable identity.

Let \((A,B)\) be an aperiodic pair of length \(g\), and \((C,D)\) one of length \(h\). Put \(P=(A+B)/2\) and \(Q=(A-B)/2\) entrywise. The supports of \(P,Q\) partition the inner indices and all their nonzero entries are signs. In the next display write \(P,Q\) for their homogeneous polynomials, and \(C,D\) for the homogeneous polynomials of the outer rows evaluated at \((X^g,Y^g)\). One form of Turyn's product is
\begin{equation}\label{eq:prod}
               E=PC+QD^*,\qquad F=PD-QC^* .
\end{equation}
The exponent of \(X\) in a product term has the unique form \(j+gk\), with \(0\leq j<g\) and \(0\leq k<h\). The partition of the inner indices therefore gives binary coefficients throughout. Expanding and cancelling the cross terms yields
\[
             EE^*+FF^*=(PP^*+QQ^*)(CC^*+DD^*).
\]
The two factors are \(g(XY)^{g-1}\) and \(2h(XY)^{g(h-1)}\) by \eqref{eq:hom}. Thus the product is an aperiodic Golay pair of length \(gh\).

Suppose now that \(g\) is even. At \((X,Y)=(t,1)\) with \(t=\pm1\), the outer rows and their reversals give the same two integers \(u=C(1)\), \(v=D(1)\). Returning to the univariate notation for length-\(gh\) rows, \eqref{eq:prod} gives
\begin{equation}\label{eq:mult}
 E(t)+\ii F(t)=w Z_t,\qquad
 w=\tfrac12\bigl((u+v)+\ii(v-u)\bigr),\qquad |w|^2=h.
\end{equation}
The multiplier is the same at both frequencies.

We use the following three classical seeds \cite{seeds,borwein}. The mask \(m\) encodes the row \(A_j=(-1)^{\lfloor m/2^j\rfloor}\), with the least significant bit at position zero. The listed rows satisfy \eqref{eq:hom}.
\begin{center}
\begin{tabular}{rrrrll}
\toprule
\(h\)&\(m_C\)&\(m_D\)&\((C(1),D(1))\)&\((C(-1),D(-1))\)&\(w\)\\
\midrule
2 & 2 & 0 & \((0,2)\) & \((2,0)\) & \(1+\ii\)\\
10 & 553 & 518 & \((2,4)\) & \((4,2)\) & \(3+\ii\)\\
26 & 60622224 & 6477200 & \((4,6)\) & \((-6,-4)\) & \(5+\ii\)\\
\bottomrule
\end{tabular}
\end{center}

\begin{lemma}[Descent by a seed]\label{lem:divide}
Take \((h,r)=(2,1),(10,3)\), or \((26,5)\), and \(w=r+\ii\). If \(h\) divides \(|z|^2\) for \(z\in\Z[\ii]\), then either \(z/w\) or \(\overline z/w\) belongs to \(\Z[\ii]\).
\end{lemma}
\begin{proof}
Write \(z=x+\ii y\). The evenness of \(x^2+y^2\) gives \(x\equiv y\pmod 2\). If \(h=2p\) with \(p=5\) or \(13\), then
\[
             (rx+y)(rx-y)\equiv-(x^2+y^2)\equiv0\pmod p .
\]
Choose \(\epsilon\in\{\pm1\}\) with \(p\mid rx+\epsilon y\). This integer is even, hence divisible by \(h\). For \(h=2\), either sign works. Since \(r^2\equiv-1\pmod h\), the integer \(r\epsilon y-x\) is also divisible by \(h\). These are precisely the numerators of the two coordinates of \((x+\ii\epsilon y)/(r+\ii)\), whose denominator is \(h\).
\end{proof}

\begin{proof}[Proof of Theorem~\ref{thm:main}]
Induct on \(a+b+c\). At each single-factor length the norm \(2n\) is respectively \(4,20,52\), with a unique orbit of representations. The table realizes that orbit at both frequencies. For the induction step write \(n=gh\), with \(h\) a seed length and \(g>1\) a classical length. Choose representatives \(z_1,z_{-1}\) of the two target orbits. By Lemma~\ref{lem:divide}, conjugating either representative if necessary gives \(z_t=wq_t\) with \(q_t\in\Z[\ii]\) and \(|q_t|^2=2g\). The induction hypothesis gives one pair with inner values \(Z_t\in[q_t]\). Every element of \([q_t]\) is a unit times \(q_t\) or \(\overline{q_t}\). Lemma~\ref{lem:conj} independently removes the latter conjugation at either frequency. Each \(Z_t\) is now a unit times \(q_t\). Equation~\eqref{eq:mult} gives the two target orbits after multiplication by the specified seed.
\end{proof}

\section{When all pairs have a proposed form}\label{sec:class}

\begin{lemma}\label{lem:class}
For a classical length \(n=2^a10^b26^c>1\), the set \(\RR(n)\) consists of a single orbit if and only if \(b+c\leq1\).
\end{lemma}
\begin{proof}
On a circle \(x^2+y^2=N\), the invariant
\[
      T(x+\ii y)=\operatorname{Re}\bigl((x+\ii y)^4\bigr)
                 =N^2-8x^2y^2
\]
separates the orbits. Indeed, its value determines \(x^2y^2\), and then \(x^2,y^2\) are the roots of \(s^2-Ns+x^2y^2\).

For \(b+c\leq1\), the norm \(2n\) is a power of 2 times \(1,5,\) or \(13\). These three norms have unique orbits represented by \(1,1+2\ii,2+3\ii\), respectively. Doubling a norm with a unique orbit preserves uniqueness. By Lemma~\ref{lem:divide} every representation of the doubled norm is, up to conjugation, \((1+\ii)z\) with \(|z|^2=N\). Its invariant is \(-4T(z)\), since \((1+\ii)^4=-4\).

For the converse, the following norms each admit the indicated distinct orbits.
\[
\begin{array}{c|ccc}
N & 200 & 520 & 1352\\ \hline
(x,y)& (2,14)& (6,22)&(14,34)\\
(u,v)& (10,10)& (14,18)&(26,26).
\end{array}
\]
Multiplicity of orbits persists under multiplication of \(N\) by \(h=2,10,26\). Indeed, for the corresponding seed multiplier \(w\),
\[
                T(wz)+T(w\overline z)=2T(w)T(z).
\]
The three values \(T(w)\) are \(-4,28,476\). If \(hN\) had a single orbit, the left side would be constant for all \(|z|^2=N\). Hence \(T(z)\) would be constant too, forcing a single orbit at \(N\). When \(b+c\geq2\), the norm \(2n\) is obtained from one of \(200=2\cdot10^2,\ 520=2\cdot10\cdot26,\ 1352=2\cdot26^2\) by multiplying by \(2,10,26\) repeatedly.
\end{proof}

\begin{proof}[Proof of Theorem~\ref{thm:classification}]
If \(b+c\leq1\), \eqref{eq:circle} and Lemma~\ref{lem:class} force the same orbit at both frequencies for every periodic pair. Lemma~\ref{lem:comp} gives a proposed form. If \(b+c\geq2\), prescribe two distinct orbits from Lemma~\ref{lem:class}. Theorem~\ref{thm:main} realizes them by an aperiodic, hence periodic, pair. Lemma~\ref{lem:comp} excludes both forms.
\end{proof}

At the first classical failure, $n=100$, use the same length-$10$ seed for the inner and outer pair. Its multiplier $3+\ii$ sends $2+4\ii$ to $2+14\ii$ and $4+2\ii$ to $10+10\ii$. The resulting pair has both classes, one at each frequency. A length-$100$ pair with these two classes can also be recovered from the synthesis formulas of Suh et al.\ \cite[paras.~0104--0124]{patent}.

\section{Length 130 and the periodic family}\label{sec:periodic}

Can a single periodic Golay pair of length $1300$ have ordinary row sums $(10,50)$ and alternating row sums $(22,46)$? We posed this question in \cite{halfarchive}. The known product of lengths $26$ and $50$ gives periodic pairs of length $1300$ \cite[Proposition~3]{dk15}. Prescribing both pairs of sums exposes a restriction of that product.

For an even inner length $g$, the product \eqref{eq:prod} accepts an aperiodic inner pair and a periodic outer pair of length $h$ \cite[Proposition~3]{dk15}. In one variable the outer identity holds modulo $z^h-1$. Substitution of $z^g$ gives the product identity modulo $z^{hg}-1$, since the inner identity holds identically. The multiplier formula \eqref{eq:mult} is unchanged. When $h$ is even, $w$ is a Gaussian integer because the outer row sums are even.

Consider the choice $g=26^c$ and $h=50$ with $c\geq1$. Both inner values have norm $2\cdot26^c\equiv2\pmod5$. They are therefore units in $(\Z/5\Z)[\ii]$. The same multiplier $w$ is applied to both values, so both outputs are divisible by $5$ in $\Z[\ii]$, or neither is. At length $1300$, $10+50\ii$ is divisible by $5$, whereas $22+46\ii$ is not. To realize such mixed choices we instead take $h=130$ and $g=10\cdot26^{c-1}$.

\subsection{Two pairs of length 130}

\begin{theorem}\label{t:130}
There are two periodic Golay pairs of length $130$. One has ordinary row sums $(2,16)$ and alternating row sums $(16,2)$. The other has ordinary row sums $(8,14)$ and alternating row sums $(14,8)$.
\end{theorem}
\begin{proof}
As in the classical seed table, encode a row by the integer $\sum_{A_j=-1}2^j$, indexing positions from zero. The following table gives both negative sets of each pair. Here $r$ and $s$ are their sizes.
\begin{center}
\begin{tabular}{cr}
\toprule
$(r,s)$ & masks of the two negative sets\\
\midrule
$(64,57)$ & 812904250637417061433547815901839870651\\
           & 773791524090964658515677532242993834125\\
$(61,58)$ & 142279677437625802268622691414900577963\\
           & 234020957107705849735301509904860625657\\
\bottomrule
\end{tabular}
\end{center}
For the two negative sets $X,Y$ let $f(d)=|X\cap(X+d)|+|Y\cap(Y+d)|$. Their autocorrelation sum at $d$ equals $260-4(r+s)+4f(d)$. Evaluating the masks gives the same value of $f(d)$ at every nonzero shift for each pair.
\[
\begin{array}{c|rr}
(r,s)&f(0)& f(d)\ (1\le d<130)\\ \hline
(64,57)&121&56\\
(61,58)&119&54
\end{array}
\]
Thus both pairs have zero autocorrelation sum at every nonzero shift. Counting the negative entries at even and odd indices gives the stated ordinary and alternating sums.
\end{proof}

\paragraph{A mixed pair at length 1300.}

At $g=10$ take the inner masks $553$ and $518$. They have ordinary sums $(2,4)$ and alternating sums $(4,2)$. For the first seed of Theorem~\ref{t:130}, $w=9+7\ii$. Equation~\eqref{eq:mult} gives
\[
 (9+7\ii)(2+4\ii)=-10+50\ii,\qquad
 (9+7\ii)(4+2\ii)=22+46\ii .
\]
Replacing $E_j$ by $-E_{j+1}$, with cyclic indices, leaves the alternating sum unchanged and makes the ordinary sum $10$. The resulting pair has the stated four positive sums.

\subsection{One multiplier for both targets}

The example uses the first length-$130$ seed. For general targets a representative of each class must be divisible by the same multiplier. At length $50\cdot26^c$ we handle the two targets with a length-$50$ seed when their divisibility by $5$ agrees. When it differs, we choose between the two length-$130$ seeds.

\begin{theorem}\label{t:main}
For every $c\ge0$ and every $(U,V)\in\RR(50\cdot26^c)^2$ there is a binary periodic Golay pair of length $50\cdot26^c$ with $[Z_1]=U$ and $[Z_{-1}]=V$.
\end{theorem}

Call $x+\ii y$ \emph{divisible by five} if both $x$ and $y$ are divisible by five. This property is invariant under signs and interchange. Write $g=26^c$.

\begin{lemma}\label{l:same}
If $c>0$, two classes of norm $100g$ can be prescribed simultaneously at length $50g$ whenever both are divisible by $5$ or neither is.
\end{lemma}
\begin{proof}
Length $50$ has periodic seeds with ordinary sums $(0,10)$ and $(6,8)$ (Theorem~\ref{thm:first}). Their multipliers are $5+5\ii$ and $7+\ii$. For $z=x+\ii y$ of norm $100g$, both coordinates are even. If both are divisible by five, they are multiples of ten. The quotient $(x+y+\ii(y-x))/10=z/(5+5\ii)$ is then integral and has norm $2g$.

Otherwise $5\nmid x$. The product $(7x+y)(7x-y)=50x^2-(x^2+y^2)$ is divisible by $25$, and $5$ cannot divide both factors. Choose $t=\pm y$ such that $25\mid7x+t$. Then $25\mid7t-x$ as well. Both numerators are even, so $(x+\ii t)/(7+\ii)$ is integral and has norm $2g$.

Under the hypothesis, the same multiplier works for both targets. Theorem~\ref{thm:main} gives an aperiodic pair at length $g$ realizing the two quotient classes. Use Lemma~\ref{lem:conj} to choose their conjugations independently, then apply \eqref{eq:mult} to recover the target classes.
\end{proof}

For the mixed case, the target that is nonzero modulo $5$ may force a choice of conjugation. The two length-$130$ multipliers have the same ratio of real to imaginary parts modulo $5$ and opposite ratios modulo $13$. This is what allows a common multiplier.

\begin{lemma}\label{l:coverage}
Let $65\mid |z|^2$ and suppose that $|z|^2$ is even. After conjugating $z$ if necessary, at least one of $w_1=9+7\ii$ and $w_2=11+3\ii$ divides $z$ in $\Z[\ii]$. If $5\mid z$, either multiplier may be prescribed, with a separate choice of conjugation for each.
\end{lemma}
\begin{proof}
For $w=r+\ii s$ the two numerators of $(x+\ii t)/w$, $t=\pm y$, are $rx+st$ and $rt-sx$, and the denominator is $130$. The numerators are even because $x,y$ have the same parity and $r,s$ are odd. Modulo $5$ and $13$ both $r,s$ are units and $r^2+s^2=0$. Hence $rx+st=0$ implies $rt-sx=0$ in either field.

The ratios $r/s$ of the two multipliers are both $2$ modulo $5$ and are $5,-5$, respectively, modulo $13$. If $(x,y)$ is nonzero modulo $5$, then $y/x=\pm 2$, so choose $t$ with $t/x=-2$ there. For this fixed sign, modulo $13$ either both coordinates vanish or $t/x=\pm5$. At least one multiplier then satisfies $rx+st\equiv0\pmod{13}$. If $5\mid z$, the congruence at $5$ imposes no sign restriction, so for either chosen multiplier we can select the sign to satisfy the congruence at $13$. Divisibility by the pairwise coprime integers $2,5,13$ proves the result.
\end{proof}

\begin{proof}[Proof of Theorem~\ref{t:main}]
At $c=0$ Theorem~\ref{thm:first} gives all four profiles of length $50$. For $c=k+1$, Lemma~\ref{l:same} handles two classes of the same status. For a mixed pair choose the multiplier allowed by the target which is not divisible by five. Lemma~\ref{l:coverage} permits the same multiplier for the other target. The two quotients have norm
\[
 100\cdot26^{k+1}/130=2\cdot10\cdot26^k.
\]
Theorem~\ref{thm:main} supplies one aperiodic pair of length $10\cdot26^k$ for the quotient classes. Apply \eqref{eq:mult} with the corresponding seed of Theorem~\ref{t:130}, orienting the two frequencies independently. This gives both prescribed classes at length $50\cdot26^{k+1}$.
\end{proof}

For the full family $50g$, again let $g=2^a10^b26^c$. The remaining case with $5\mid g$ uses a length-$50$ seed.

\begin{lemma}\label{thm:five}
If $5\mid g$ then every ordered pair of arithmetic endpoint classes of norm $100g$ occurs at length $50g$.
\end{lemma}
\begin{proof}
Use a length-$50$ outer pair with ordinary sums $(6,8)$ and multiplier $w=7+\ii$. If $x^2+y^2=100g$ then $125\mid x^2+y^2$. We claim that $25$ divides $7x+y$ or $7x-y$. If $5\nmid x$, their product $50x^2-(x^2+y^2)$ is divisible by $25$, and they cannot both be divisible by $5$. If $5\mid x$, write $x=5u$, $y=5v$. Then $5\mid u^2+v^2$, so one of $7u+v$ and $7u-v$ is divisible by $5$. This proves the claim in both cases.

Choose $t=y$ or $-y$ with $25\mid7x+t$. Then $25\mid7t-x$ because $7(7x+t)-(7t-x)=50x$. Both numerators are even. Thus $(x+\ii t)/(7+\ii)$ is integral of norm $2g$. Descent applies to both target values independently. Theorem~\ref{thm:main}, Lemma~\ref{lem:conj}, and the periodic product realize them simultaneously.
\end{proof}

\begin{proof}[Proof of Theorem~\ref{t:all}]
If $a>0$, the length $n=2^{a-1}10^{b+2}26^c$ is classical and Theorem~\ref{thm:main} applies. If $b>0$, apply Lemma~\ref{thm:five} at the inner length $2^a10^b26^c$. For $a=b=0$, use Theorem~\ref{t:main}.
\end{proof}

Every length $50\cdot2^a10^b26^c$ admits a counterexample to the two proposed forms. Lemma~\ref{lem:class} shows that the existence of distinct classes at norm $100$ persists under multiplication by $2,10,26$. Theorem~\ref{t:all} realizes distinct classes together, and Lemma~\ref{lem:comp} applies. In particular $50\cdot10^b26^c$ gives a nonclassical family, since the combined multiplicity of $5$ and $13$ exceeds that of $2$ by one.

At length $130$ itself the two displayed pairs realize the two diagonal choices. The open case is a pair with classes $[2+16\ii]$ and $[8+14\ii]$ at different frequencies. Alternating negation would then give the other order. Appendix~\ref{app:fold} gives an equivalent problem involving rows of length $65$ and their supports.

\paragraph{Data availability.}
The supplementary files include the explicit sequences, verification scripts, and a Lean~4 formalization. Earlier versions of the results are archived in \cite{halfarchive,seedarchive}.

\paragraph{Author contributions and use of AI.}
Peiwei Wu and Qian Peng jointly chose a single length-$1300$ pair
with ordinary row sums $(10,50)$ and alternating row sums $(22,46)$
as the target.
They worked with OpenAI Codex to analyze why divisibility by five
prevents the product of lengths $26$ and $50$ from meeting this target.
Both authors directed the search for length-$130$ pairs and discussed how
to extend the construction to a family. Codex helped find the two seeds
and develop the general argument. The first seed gives the required
pair at length $1300$. The second supplies the other multiplier for the
family theorem.

Both authors contributed to the writing and reviewed the mathematical
claims and verification results of the length-$130$ study. Codex also
assisted with checking published difference families, developing the
Lean formalization, and drafting and revising the manuscript. Both
authors take responsibility for the paper.

\appendix

\section{Search for the two length-130 pairs}
We searched for negative sets invariant under multiplication by $61$ in $\Z/130\Z$. Multiplier orbits and compression are used in \cite{dk13,dk15,lkb} and in constructions with prime half-lengths $73$ and $97$ \cite{gsi}. The lifting step is also used in the SAT approach of Andraschko, Kotsireas, and Kreuzer \cite{akksat}. Here multiplication by $61$ has order three. In each residue class modulo ten it has one fixed point and four three-cycles. An invariant row therefore has sum $13-2(e+3t)$ in that residue class, where $e\in\{0,1\}$ records the fixed point and $t$ counts the chosen three-cycles. Compression to ten entries retains complementarity \cite{dk13}. We matched compressed rows with the required sums and complementary correlations, then lifted them by choosing fixed points and cycles. A weighted sum of difference multiplicities modulo $2^{64}$ selected candidates for the exact shift test. The compressed rows for the two certificates, in residue order, are
\[
\begin{array}{c|r}
(2,16)&(-1,-5,5,1,-1,1,-1,1,7,-5)\\
       &(-1,-1,-1,-1,-1,5,5,-1,7,5)\\
(8,14)&(-1,-5,1,-5,5,1,5,1,1,5)\\
       &(-1,-1,5,5,1,-1,1,-5,5,5).
\end{array}
\]

\section{Extensions from periodic seeds}
Keep $g=2^a10^b26^c$ with $a,b,c\geq0$.

\begin{theorem}\label{thm:prime}
Let $p$ be an odd prime for which a periodic Golay pair of length $2p$ exists. At $n=2pg$, every ordered choice in $\RR(n)^2$ occurs for a periodic Golay pair. At this length every periodic pair has a proposed compression form if and only if $b+c=0$.
\end{theorem}
\begin{proof}
Fix one outer pair of length $2p$ and its multiplier $w=r+\ii s$. Then $|w|^2=2p$. We first show that if $2p$ divides $|z|^2$ then $w$ divides $z$ or $\overline z$ in $\Z[\ii]$. Write $z=x+\ii y$. Modulo $p$, the coordinates $r,s$ cannot both vanish, since $p^2$ does not divide $2p$. The relation $r^2+s^2=0\pmod p$ then makes both nonzero. From
\[
 (rx+sy)(rx-sy)=r^2x^2-s^2y^2\equiv-s^2(x^2+y^2)\equiv0\pmod p
\]
choose $\epsilon=\pm1$ with $rx+\epsilon sy\equiv0$. Multiplying $r\epsilon y-sx$ by $r$ shows it too is zero modulo $p$. Both numerators are even because $x,y$ have the same parity and so do $r,s$. Division by $2p$ gives the two integer coordinates of $(x+\ii\epsilon y)/w$.

If $g>1$, apply this descent separately to the two target classes. Their quotients have norm $2g$. Theorem~\ref{thm:main} prescribes the quotients at the two inner frequencies, and Lemma~\ref{lem:conj} orients them independently for multiplication by $w$. This proves the realization assertion. For $g=1$, descent leaves norm $2$. Its four representatives are unit multiples of $1+\ii$, so norm $4p$ has a unique class. The given seed realizes it at both frequencies.

For the classification, this uniqueness persists under any number of doublings, as in Lemma~\ref{lem:class}. Conversely suppose $b+c>0$. Put $z=2+4\ii$ if $b>0$, and $z=4+6\ii$ otherwise. For $z=u+\ii v$ one has
\[
 T(wz)-T(w\overline z)
 =-32rs(r-s)(r+s)uv(u-v)(u+v).
\]
All factors are nonzero. In particular, an axis value for $w$ would make $2p$ a square, and equal absolute coordinates would make $p$ a square. Thus multiplying by the first factor $10$ or $26$ produces a norm with two distinct classes. Their multiplicity persists through the remaining classical factors by the proof of Lemma~\ref{lem:class}. Joint realization and Lemma~\ref{lem:comp} now give a counterexample.
\end{proof}

For example, the length-$34$ rows with masks $338105599$ and $1229244043$ occur in Lumsden's data \cite{data}. Their periodicity is checked directly in the formalization. Thus the classification above holds unconditionally for every length $34\cdot2^a10^b26^c$.

\begin{theorem}\label{thm:amp}
If $h$ is a positive even length supporting a periodic Golay pair, every $hg$ with $b+c\ge2$ admits a counterexample.
\end{theorem}
\begin{proof}
Fix a periodic seed and its multiplier $w$. For $b+c\ge2$ choose an aperiodic pair of length $g$ with $T(Z_1)\ne T(Z_{-1})$ by Theorems~\ref{thm:main} and~\ref{thm:classification} and Lemma~\ref{lem:class}. If all its oriented products at $hg$ had matching orbits, applying the assumption with neither inner value conjugated and then with both conjugated would give
\[
  2T(w)\bigl(T(Z_1)-T(Z_{-1})\bigr)=0.
\]
Here $T(w)=(r^2-2rs-s^2)(r^2+2rs-s^2)\ne0$ for nonzero $w=r+\ii s$. Otherwise $(r\pm s)^2=2s^2$ would force $r=s=0$. This proves the claim.
\end{proof}

\section{A criterion at half the length}\label{app:fold}

Let $n=2m>0$. Fold a binary row $A$ at opposite positions by writing
\[
 P_j=(A_j+A_{j+m})/2,\qquad Q_j=(A_j-A_{j+m})/2
 \quad(0\le j<m).
\]
Write $R,S$ for the corresponding rows from $B$. At each position exactly one of $P_j,Q_j$ is a sign and the other is zero, and the same holds for $R_j,S_j$. Conversely, this condition recovers binary rows by $A_j=P_j+Q_j$, $A_{j+m}=P_j-Q_j$ and the analogous formulas for $B$.

Extend $P,R$ periodically with period $m$, and extend $Q,S$ by $Q_{j+m}=-Q_j$, $S_{j+m}=-S_j$. For the respective extensions define
\[
 C_+(s)=\sum_{j=0}^{m-1}(P_jP_{j+s}+R_jR_{j+s}),\qquad
 C_-(s)=\sum_{j=0}^{m-1}(Q_jQ_{j+s}+S_jS_{j+s}).
\]
The periodic component is the twofold compression of \cite[Theorem~3]{dk13} divided by two. The second sum uses negaperiodic correlation, an instance of the phased correlations studied in \cite{egan}.

\begin{theorem}\label{thm:fold}
Consider all choices of length-$m$ ternary rows $P,Q,R,S$ with the support condition above and
\[
 C_+(s)=C_-(s)=m\,\mathbf{1}_{s=0}\qquad(0\le s<m).
\]
Put $U=P(1)+\ii R(1)$, and set
\[
 V=\begin{cases}
 P(-1)+\ii R(-1),&m\text{ even},\\
 Q(-1)+\ii S(-1),&m\text{ odd}.
 \end{cases}
\]
The ordered pairs $([2U],[2V])$ obtained in this way are exactly the pairs of endpoint classes of binary periodic Golay pairs of length $2m$. In particular, the proposed compression forms hold for all such pairs exactly when every compatible quadruple has $[U]=[V]$.
\end{theorem}
\begin{proof}
For $0\le s<m$, the two original correlation sums at shifts $s$ and $s+m$ are $2(C_+(s)+C_-(s))$ and $2(C_+(s)-C_-(s))$, respectively. The mixed terms cancel between opposite indices, and shifting the second index by $m$ changes the sign of the antiperiodic component. The required correlation conditions are therefore equivalent in both directions. Summing opposite entries gives $A(1)=2P(1)$. The identity $(-1)^{j+m}=(-1)^m(-1)^j$ gives $A(-1)=2P(-1)$ for even $m$ and $2Q(-1)$ for odd $m$. The same calculation applies to $B$. Reconstruction gives every asserted realization, and Lemma~\ref{lem:comp} yields the last statement.
\end{proof}

When $m$ is odd, multiplying the antiperiodic rows by $(-1)^j$ makes them periodic. Equivalently one may index the double-length rows by $(j\bmod 2,j\bmod m)$ and write them as $P_{j\bmod m}+(-1)^jQ'_{j\bmod m}$. The ordinary sums of the two shorter periodic complementary pairs then prescribe the two frequencies independently subject to their supports fitting together.

\end{document}